\documentclass[aps,prb,reprint,superscriptaddress,amsmath,amssymb,floatfix]{revtex4-2}

\usepackage{graphicx}
\usepackage{dcolumn}
\usepackage{bm}
\usepackage{hyperref}

\hypersetup{
  colorlinks=true,
  linkcolor=blue,
  citecolor=blue,
  urlcolor=blue
}

\begin{document}

\title{Orbital-Mixing Stabilization and Segment-Length Selection of Staggered Magnetic States in Bulk FeSe}

\author{Zhixin Liu}
\email{sx2421006@nuaa.edu.cn}
\affiliation{Department of Physics, Nanjing University of Aeronautics and Astronautics, Nanjing 210016, China}

\date{\today}

\begin{abstract}
First-principles calculations of bulk FeSe repeatedly find staggered collinear magnetic segments---notably dimers (22) and trimers (33)---lying below the stripe antiferromagnetic (SAFM) phase within a few meV/Fe. To separate the mechanisms that stabilize short segments from those that pick a preferred segment length, we introduce site- and orbital-resolved local moment and off-diagonal occupation constraints within the projector augmented-wave (PAW) formalism of \textsc{vasp} and apply them at fixed common square geometry [PBE+D3(BJ), Dudarev $U_{\mathrm{eff}}=0.45\;\mathrm{eV}$]. At zero applied field, 22 and 33 sit $5.60$ and $7.55\;\mathrm{meV/Fe}$ below SAFM, with 33 forming the strict minimum across segment lengths $n=2$--$6$ ($1.95\;\mathrm{meV/Fe}$ below 22), whereas checkerboard N\'eel order lies $+60.31\;\mathrm{meV/Fe}$ above SAFM. Holding each phase at its site-by-site native Fe moments while partially suppressing two segment-end real off-diagonal mixings ($d_{xy}$--$d_{yz}$ and $d_{xz}$--$d_{x^2-y^2}$) raises 22 and 33 relative to SAFM by $3.76$ and $3.18\;\mathrm{meV/Fe}$, respectively, yet widens the $33-22$ splitting to $-2.54\;\mathrm{meV/Fe}$. Conversely, matching all 24 Fe moment magnitudes to the SAFM value ($2.386\,\mu_B$) destabilizes both multimers equally by $2.02\;\mathrm{meV/Fe}$ while leaving the $33-22$ advantage nearly untouched at $-1.95\;\mathrm{meV/Fe}$, accompanied by a large internal re-compensation between Hubbard and band energies. Under matched moments, a parameter-free nearest-neighbor spin-environment additive model still predicts the wrong sign for $E_{33}-E_{22}$ ($+1.19$ vs $-1.95\;\mathrm{meV/Fe}$), and $99.0\%$ of the minority-spin $d_{z^2}/d_{xz}$ occupation contrast between trimer center and segment ends survives. Together with directional $e_g$ linear-field slope decompositions and period-matched Se height modulations that steer $E_{33}-E_{22}$ bidirectionally to $-0.89$ and $-2.56\;\mathrm{meV/Fe}$, these results demonstrate that segment-end off-diagonal hybridization drives the shared stabilization of short magnetic segments, whereas segment-length selection rests on intra-segment orbital differentiation coupled to periodic ligand displacements.
\end{abstract}

\maketitle

\section{Introduction}\label{sec:intro}

Iron selenide ($\alpha$-FeSe) occupies a distinctive corner of the iron-based superconductor family~\cite{Hsu2008,Bohmer2018,Coldea2018,Kreisel2020}. At ambient pressure it undergoes a tetragonal-to-orthorhombic structural transition near $90\;\mathrm{K}$ driven by electronic nematicity~\cite{McQueen2009,Bohmer2015,Baek2015,Watson2015}, yet develops no static long-range magnetic order down to the superconducting state~\cite{Glasbrenner2015,Wang2015NatPhys,YuSi2015,Chubukov2016}. Inelastic neutron scattering nonetheless reveals strong low-energy stripe antiferromagnetic (SAFM) fluctuations competing closely with checkerboard N\'eel fluctuations across both the orthorhombic and tetragonal phases~\cite{WangStripe2016,Wang2016,Liu2025}, while modest hydrostatic pressure of order $1\;\mathrm{GPa}$ swiftly stabilizes static stripe order~\cite{Sun2016,Kothapalli2016}. Understanding how local magnetic correlations remain robust while long-range order is easily frustrated remains a central problem in iron chalcogenide physics~\cite{Ma2009,Moon2010,Yin2011}.

From a real-space viewpoint, the stripe phase consists of parallel spin chains running along one Fe--Fe axis ($y$) coupled antiferromagnetically along the perpendicular axis ($x$). Truncating those continuous ferromagnetic chains with periodic antiferromagnetic domain walls produces staggered segments of finite length $n$ while preserving interchain antiferromagnetism. Cao \textit{et al.}\ first showed that staggered dimers ($n=2$, denoted 22) can lie lower in energy than SAFM in density functional theory (DFT)~\cite{Cao2015}. Liu, Lu, and Xiang expanded this comparison across multiple segment lengths and mixed packings, finding that dimers, trimers ($n=3$, denoted 33), and disordered mixtures form a nearly degenerate manifold below SAFM, accompanied by real-space charge accumulation around domain walls and bridging Se sites~\cite{Liu2016}.

This few-meV/Fe competition is acutely sensitive to local orbital and electronic correlations. Diffusion quantum Monte Carlo studies demonstrated that minority-spin $d_{3z^2-r^2}$ occupation depends strongly on the number of parallel nearest neighbors, rising sharply in checkerboard N\'eel order~\cite{Busemeyer2016}. Meta-generalized-gradient calculations using $r^2\mathrm{SCAN}+\mathrm{rVV10}$, by contrast, yield SAFM as the lowest collinear state with energy decreasing monotonically as segment length increases~\cite{Myers2025}. Meanwhile, studies of paramagnetic nematic FeSe identified off-diagonal Fe-$3d$ orbital mixing as a symmetry-allowed $E_u$ nematic order parameter~\cite{Long2020,Li2026}, alongside x-ray linear dichroism evidence for spontaneous orbital polarization~\cite{Occhialini2023}. In magnetic calculations, effective exchange parameters extracted from total energies also vary appreciably with the Fe local moment magnitude~\cite{Ghosh2024}. Because local moment relaxation, segment-end orbital hybridization, and atomic displacements occur simultaneously in unconstrained DFT relaxations, comparing final total energies alone cannot assign quantitative energy shares to each degree of freedom.

Splitting the competition into two distinct questions clarifies the physics immediately. First, why do finite segments (22 and 33) gain several meV/Fe over continuous stripe chains despite introducing antiparallel domain walls? Second, every Fe atom in 22 sits at a segment end (one parallel and one antiparallel neighbor along $y$), whereas only $2/3$ of the Fe sites in 33 are segment ends and the remaining $1/3$ are central sites with two parallel neighbors like SAFM. If stabilization came purely from segment ends, 22 should outpace 33; why, instead, does 33 sit below both 22 and longer segments ($n=4$--$6$)?

To answer both questions directly within a single electronic functional and fixed ionic coordinates, we implement site- and spin-resolved local moment constraints and off-diagonal orbital mixing penalties inside the projector augmented-wave (PAW) $3d$ subspace of \textsc{vasp}. By running two clean control experiments on the same square supercell---matching all Fe local moment amplitudes to the SAFM level, and holding each state's native moments fixed while suppressing two segment-end real off-diagonal mixings---and pairing them with reconstructed real-space $3d$ minority-spin electron densities, smooth 98-$k$-point projected densities of states (PDOS), directional $e_g$ linear-field probes, and period-matched Se height displacements, we disentangle short-segment stabilization from segment-length selection.

\section{Model Geometry and Constrained PAW Orbital Method}\label{sec:method}

We orient the $y$ axis along the ferromagnetic Fe--Fe chain direction of SAFM, $x$ along the perpendicular antiferromagnetic direction, and $z$ normal to the Fe plane. Along a single chain, a periodic collinear segment texture of length $n$ is written as
\begin{equation}
s_j = (-1)^{\lfloor j/n \rfloor}, \qquad s_{j+2n}=s_j,
\label{eq:texture}
\end{equation}
with adjacent chains along $x$ carrying opposite sign, giving a parallel intrachain bond fraction $f_\parallel = 1 - 1/n$. Thus $n=1, 2, 3$ correspond to checkerboard N\'eel ($f_\parallel=0$), dimer 22 ($f_\parallel=1/2$), and trimer 33 ($f_\parallel=2/3$), while continuous SAFM corresponds to $f_\parallel=1$ [Fig.~\ref{fig:structure}(a)]. Our primary controlled comparisons use a $2\times 12$ supercell ($24$ Fe and $24$ Se atoms) commensurate with all four orders. Starting from a common orthorhombic cell $O$ ($a=5.3080\;\text{\AA}$, $b=32.0052\;\text{\AA}$, $c=5.4800\;\text{\AA}$), we enforce equal nearest-neighbor Fe--Fe spacing ($2.6605\;\text{\AA}$) at conserved in-plane area to construct a common square reference cell $R_0$ ($5.3211\times 31.9265\times 5.4800\;\text{\AA}$, uniform Se height $z_{\mathrm{Se}}=1.4543\;\text{\AA}$) that eliminates preset structural anisotropy. Longer segments 44, 55, and 66 are evaluated on matched square $2\times 8$, $2\times 10$, and $2\times 12$ supercells against same-cell SAFM references, while directional $e_g$ linear-field sweeps use independently relaxed and subsequently frozen native geometries $R_\alpha$ (Appendix~\ref{app:details}).

All electronic structure calculations use collinear \textsc{vasp}~6.4.3~\cite{Kresse1996} with standard PBE PAW potentials~\cite{Blochl1994,Kresse1999,PBE1996}, Grimme D3(BJ) dispersion~\cite{Grimme2010,Grimme2011}, and Dudarev $U_{\mathrm{eff}}=0.45\;\mathrm{eV}$ on the Fe $3d$ shell~\cite{Dudarev1998}, without spin-orbit coupling. We employ a $400\;\mathrm{eV}$ plane-wave cutoff, nonspherical PAW gradient corrections (\texttt{LASPH}), $l=4$ augmentation mixing, a $(0,1/2,0)$-shifted $7\times 2\times 7$ Monkhorst--Pack $k$ mesh~\cite{Monkhorst1976} ($98$ full-BZ $k$ points for constrained and Se-displacement runs), Gaussian smearing $\eta=0.02\;\mathrm{eV}$, and total-energy convergence of $10^{-7}\;\mathrm{eV}$/cell. Unless marked as per-cell, energies are normalized per Fe atom and phase differences are defined as $\Delta E_{\alpha-\beta}=E_\alpha - E_\beta$. When analyzing local spin occupations and PDOS, global spin labels on each Fe site are aligned to local majority (maj) and minority (min) spin according to the converged site moment sign $s_i$.

To control local moments and orbital coherences independently within the same PAW subspace~\cite{Dederichs1984,Wu2005,Dorado2009}, we work directly with the full-radial five-dimensional Fe $3d$ on-site occupation matrix in real spherical harmonics $(xy, yz, z^2, xz, x^2-y^2)$:
\begin{align}
n^{i\sigma}_{\mu\nu} &= \sum_{a,b\in l=2} S^{i,2}_{ab}\,\rho^{i\sigma}_{a\mu,b\nu}, \nonumber\\
E_{U,i} &= \frac{U_{\mathrm{eff}}}{2}\sum_{\sigma}\operatorname{Tr}\!\left[n^{i\sigma}-(n^{i\sigma})^2\right],
\label{eq:occ_eu}
\end{align}
where $S^{i,2}_{ab}$ is the all-electron partial-wave overlap, $m_i = \operatorname{Tr}(n^{i\uparrow}-n^{i\downarrow})$ gives the signed local $3d$ moment ($m_i\mu_B$), and $N_{d,i}=\operatorname{Tr}(n^{i\uparrow}+n^{i\downarrow})$ is the shell occupation. Linear auxiliary probes combine a spin-independent real symmetric matrix $D=\lambda A$ with site-dependent longitudinal spin shifts $b_i$ (shifting up/down $3d$ levels by $\pm b_i$), contributing
\begin{equation}
E_{\mathrm{lin},i} = \sum_{\sigma}\operatorname{Tr}(D n^{i\sigma}) + b_i m_i.
\label{eq:elin}
\end{equation}
In our equal-moment control, quadratic penalties are switched off and $b_i=s_i\beta_i$ brings every Fe moment amplitude $|m_i|$ to the SAFM target $m^*=2.38586$, leaving all five $3d$ diagonal and off-diagonal components free to relax self-consistently. For directional $e_g$ sweeps ($a=d_{z^2}$, $b=d_{x^2-y^2}$), we set $b_i=0$ and apply traceless diagonal-splitting and real-mixing operators,
\begin{align}
A_{\mathrm{diag}} &= \tfrac{1}{2}\bigl(|a\rangle\langle a| - |b\rangle\langle b|\bigr), \nonumber\\
A_{\mathrm{mix}}  &= \tfrac{1}{2}\bigl(|a\rangle\langle b| + |b\rangle\langle a|\bigr).
\label{eq:eg_ops}
\end{align}

To suppress the two real off-diagonal mixings that emerge spontaneously at segment ends---$p=1\,(xy,yz)$ and $p=2\,(xz,x^2-y^2)$---we define $q_{ip\sigma} = \tfrac{1}{2}\operatorname{Re}(n^{i\sigma}_{\mu_p\nu_p}+n^{i\sigma}_{\nu_p\mu_p})$ and add site- and spin-resolved quadratic penalties alongside a local moment restraint:
\begin{equation}
P_{M,i} = \tfrac{1}{2}K_{M,i}(m_i - t_i)^2, \qquad
P_{q,i} = \tfrac{1}{2}K_q \sum_{\sigma,p} q_{ip\sigma}^{\,2}.
\label{eq:penalties}
\end{equation}
Functional variation yields $(V_q^{i\sigma})_{\mu_p\nu_p}=(V_q^{i\sigma})_{\nu_p\mu_p}=\tfrac{1}{2}K_q q_{ip\sigma}$ (the factor $1/2$ accounts for both conjugate off-diagonal entries in the trace) and $\pm K_{M,i}(m_i-t_i)I_5$ for the moment penalty. The total auxiliary potential enters the nonlocal PAW Hamiltonian via $\Delta D^{i\sigma}_{a\mu,b\nu}=S^{i,2}_{ab}(V_{\mathrm{aux}}^{i\sigma})_{\mu\nu}$, with double-counting correction $P_{M,i}+P_{q,i}-\sum_\sigma\operatorname{Tr}(V_{\mathrm{pen}}^{i\sigma}n^{i\sigma})$ added so that \textsc{vasp}'s variational free energy $E_{\mathrm{aug}}=\mathrm{TOTEN}/N_{\mathrm{Fe}}$ satisfies exact conjugate derivative relations (verified to within $0.25\%$ by self-consistent finite differences in Appendix~\ref{app:details}). Subtracting all explicit auxiliary terms on the converged density recovers the underlying base-functional energy:
\begin{equation}
E_{\mathrm{base}} = E_{\mathrm{aug}} - \frac{1}{N_{\mathrm{Fe}}}\sum_{i=1}^{N_{\mathrm{Fe}}}\bigl(E_{\mathrm{lin},i}+P_{M,i}+P_{q,i}\bigr),
\label{eq:ebase}
\end{equation}
which reduces to the zero-field energy $E_{\mathrm{zf}}$ when all auxiliary fields and stiffnesses vanish.

\section{Nonmonotonic Segment-Length Energetics and Real-Space Electron Rearrangement}\label{sec:zero_field}

\begin{figure*}[tbp]
\centering
\includegraphics[width=\textwidth]{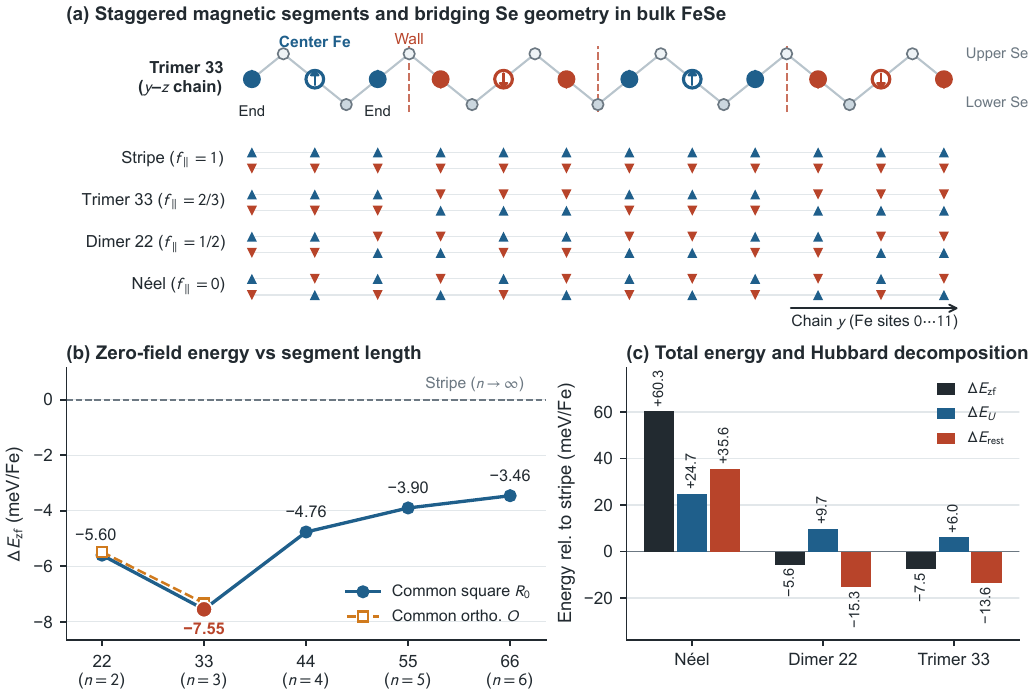}
\caption{Magnetic segment geometry and zero-field energetics in bulk FeSe. (a) Top: side-view schematic of trimer 33 along a $y$--$z$ Fe--Se chain showing alternating upper/lower bridging Se atoms, antiferromagnetic domain walls (dashed vertical lines), segment-end Fe sites (filled circles), and central Fe sites (open circles). Bottom: two-chain in-plane spin patterns for stripe (SAFM), 33, 22, and N\'eel orders with parallel intrachain bond fraction $f_\parallel$. (b) Zero-field energy differences $\Delta E_{\mathrm{zf}}$ relative to same-cell SAFM across segment lengths $n=2$--$6$ on the common square spacing $R_0$, together with $n=2,3$ on the common orthorhombic lattice $O$. (c) Total energy difference $\Delta E_{\mathrm{zf}}$, full Dudarev Hubbard energy $\Delta E_U$, and remainder $\Delta E_{\mathrm{rest}}\equiv\Delta(E_{\mathrm{zf}}-E_U)$ relative to SAFM on $R_0$.}
\label{fig:structure}
\end{figure*}

Figure~\ref{fig:structure}(b,c) and Table~\ref{tab:hubbard} summarize the zero-field energy landscape across collinear segment lengths. Breaking every intrachain ferromagnetic bond to form checkerboard N\'eel order ($n=1$) costs $+60.310\;\mathrm{meV/Fe}$ on the common square lattice $R_0$. Retaining short ferromagnetic segments reverses the sign dramatically: dimer 22 ($n=2$) and trimer 33 ($n=3$) drop to $-5.598$ and $-7.549\;\mathrm{meV/Fe}$ below SAFM. Extending the segment length further to 44, 55, and 66 raises $\Delta E_{\mathrm{zf}}$ monotonically back toward the stripe asymptote ($-4.764$, $-3.899$, and $-3.458\;\mathrm{meV/Fe}$) as the wall density $1/n$ diminishes. Trimer 33 thus forms a well-defined global energy minimum across $n=1$--$\infty$, sitting $1.952\;\mathrm{meV/Fe}$ below 22 ($-1.930\;\mathrm{meV/Fe}$ in the $\eta\to 0$ extrapolated limit). On the common orthorhombic lattice $O$, 22 and 33 lie at $-5.484$ and $-7.329\;\mathrm{meV/Fe}$ relative to SAFM ($\Delta E_{33-22}=-1.845\;\mathrm{meV/Fe}$), confirming that both short-segment stabilization and trimer selection are electronic in origin and do not rely on orthorhombic strain.

\begin{table}[tbp]
\caption{Zero-field energy decomposition on the common square lattice $R_0$ (in meV/Fe), splitting total free-energy differences $\Delta E_{\mathrm{zf}}$ into the full Dudarev Hubbard term $\Delta E_U$ and the remainder $\Delta E_{\mathrm{rest}}\equiv\Delta(E_{\mathrm{zf}}-E_U)$. The rightmost column lists the mean local $3d$ moment difference $\Delta\overline{|M_d|}$ in $\mu_B$/Fe (SAFM reference: $2.3859\,\mu_B$).}
\label{tab:hubbard}
\begin{ruledtabular}
\begin{tabular}{ldddd}
Comparison & \multicolumn{1}{c}{$\Delta E_{\mathrm{zf}}$} & \multicolumn{1}{c}{$\Delta E_U$} & \multicolumn{1}{c}{$\Delta E_{\mathrm{rest}}$} & \multicolumn{1}{c}{$\Delta\overline{|M_d|}$} \\
\hline
$22 - \mathrm{SAFM}$   & -5.598 & +9.676  & -15.274 & -0.0833 \\
$33 - \mathrm{SAFM}$   & -7.549 & +6.039  & -13.589 & -0.0602 \\
$\text{N\'eel} - \mathrm{SAFM}$ & +60.310 & +24.715 & +35.595 & -0.2573 \\
$33 - 22$              & -1.952 & -3.637  & +1.685  & +0.0231 \\
\end{tabular}
\end{ruledtabular}
\end{table}

Splitting $\Delta E_{\mathrm{zf}}$ into the complete Dudarev term $\Delta E_U$ and the remaining functional contribution $\Delta E_{\mathrm{rest}}\equiv\Delta(E_{\mathrm{zf}}-E_U)$ (Table~\ref{tab:hubbard}) reveals opposite compensation patterns for the two energy scales. Relative to SAFM, the modest local moment reduction in 22 ($2.303\,\mu_B$) and 33 ($2.326\,\mu_B$) makes $\Delta E_U$ \emph{positive} ($+9.676$ and $+6.039\;\mathrm{meV/Fe}$); both multimers win strictly through larger negative $\Delta E_{\mathrm{rest}}$ ($-15.274$ and $-13.589\;\mathrm{meV/Fe}$). Between 33 and 22, however, the signs invert: $\Delta E_U(33-22)=-3.637\;\mathrm{meV/Fe}$ while $\Delta E_{\mathrm{rest}}(33-22)=+1.685\;\mathrm{meV/Fe}$. Even at zero field, stabilizing short segments against stripe order and selecting 33 over 22 involve distinct balances of on-site correlation and kinetic/electrostatic energy.

\begin{figure*}[tbp]
\centering
\includegraphics[width=\textwidth]{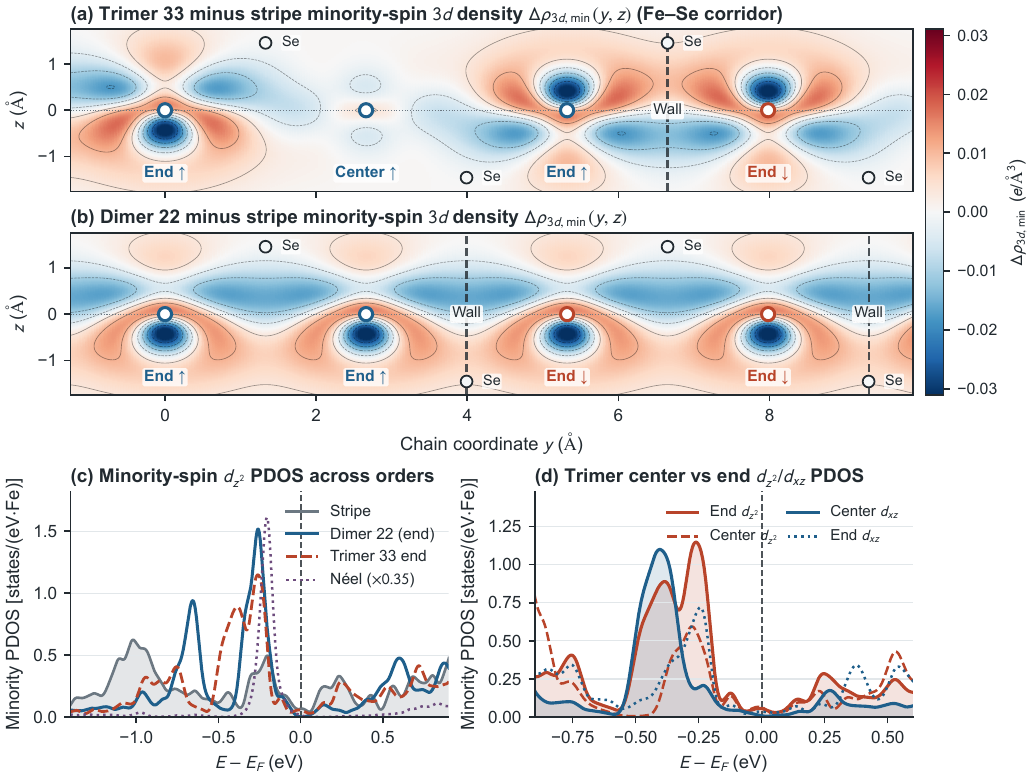}
\caption{Real-space minority-spin Fe $3d$ density rearrangement and 98-$k$-point smooth PDOS on the common square geometry $R_0$. (a),(b) Local minority-spin $3d$ density difference $\Delta\rho_{3d,\min}(y,z)$ relative to SAFM for trimer 33 and dimer 22, evaluated on the Fe--Se tetrahedral corridor slice $x=x_{\mathrm{Fe}}+0.48\;\text{\AA}$ from the converged $5\times 5$ PAW occupation matrices. Open circles mark Fe sites and bridging Se projections; dashed vertical lines mark magnetic domain walls. (c) Smooth local minority-spin $d_{z^2}$ PDOS (Gaussian broadening $25\;\mathrm{meV}$) across SAFM, 22, 33 segment ends, and N\'eel (scaled by $0.35$). (d) Comparison of minority-spin $d_{z^2}$ and $d_{xz}$ PDOS on central versus segment-end Fe sites inside trimer 33.}
\label{fig:clouds_pdos}
\end{figure*}

To visualize how truncating stripe chains reshapes the Fe $3d$ shell in real space and energy, we reconstruct the local minority-spin $3d$ electron density $\rho_{3d,\min}(\mathbf{r})=\sum_{i,\mu,\nu} n^{i,\min}_{\mu\nu}\phi_\mu(\mathbf{r}-\mathbf{R}_i)\phi_\nu(\mathbf{r}-\mathbf{R}_i)$ from the converged PAW occupation matrices and plot $\Delta\rho_{3d,\min}(y,z)$ relative to SAFM along the tetrahedral Fe--Se corridor slice $x=x_{\mathrm{Fe}}+0.48\;\text{\AA}$ [Fig.~\ref{fig:clouds_pdos}(a,b)]. At every segment-end Fe site (all sites in 22; the outer sites of each trimer in 33), minority-spin charge is depleted from equatorial in-plane regions (blue) and piled into out-of-plane $\pm z$ lobes tilted asymmetrically toward the adjacent domain-wall Se bridge (red). Two on-site matrix features produce this real-space tilt: an increase in minority-spin $d_{z^2}$ occupation from $0.4478$ (SAFM) to $0.5620$ (22) and $0.5597$ (33 ends), combined with broken local $y$-reflection symmetry that activates real off-diagonal mixings $q_1=\operatorname{Re}n_{xy,yz}$ and $q_2=\operatorname{Re}n_{xz,x^2-y^2}$ (rms values $0.0352/0.0558$ in 22 and $0.0396/0.0618$ at 33 ends). By contrast, the central Fe site of trimer 33 sits between two parallel neighbors, enforces $q_1=q_2=0$ by symmetry, and shows an almost featureless $\Delta\rho_{3d,\min}$ closely resembling SAFM.

The smooth 98-$k$-point minority-spin PDOS in Fig.~\ref{fig:clouds_pdos}(c,d) links this spatial pattern to the electronic spectrum. In SAFM, occupied minority-spin $d_{z^2}$ weight resides primarily in a broad band near $-1.0\;\mathrm{eV}$. Introducing domain walls in 22 and 33 segment ends reorganizes this weight into well-separated peaks near $-0.65$ and $-0.25\;\mathrm{eV}$ while preserving a deep pseudogap at $E_F$. Pushing wall density to the N\'eel limit ($f_\parallel=0$, $|M_d|=2.129\,\mu_B$) raises minority $d_{z^2}$ occupation to $0.6724$ and piles up a sharp narrow peak at $-0.18\;\mathrm{eV}$ just below $E_F$ [Fig.~\ref{fig:clouds_pdos}(c)], visually explaining why excessive wall density incurs $+60.31\;\mathrm{meV/Fe}$. Inside trimer 33 [Fig.~\ref{fig:clouds_pdos}(d)], segment ends carry the prominent $-0.25\;\mathrm{eV}$ $d_{z^2}$ peak, whereas central Fe suppresses that near-$E_F$ $d_{z^2}$ weight and shifts spectral density into a strong $d_{xz}$ peak centered near $-0.42\;\mathrm{eV}$.

\section{Segment-End Off-Diagonal Mixing and Shared Stabilization}\label{sec:quench}

\begin{table}[tbp]
\caption{Core controlled phase energy differences $\Delta E_{\mathrm{base}}$ (in meV/Fe) on the common square geometry $R_0$. Row 2 matches all 24 Fe local moment amplitudes to the SAFM value ($2.3859\,\mu_B$, $K_q=0$). Row 3 holds each state at its native site-by-site Fe moments ($K_M=2\;\mathrm{eV}$) while partially suppressing segment-end $q_1,q_2$ mixing ($K_q=4\;\mathrm{eV}$).}
\label{tab:controls}
\begin{ruledtabular}
\begin{tabular}{lddd}
Condition & \multicolumn{1}{c}{$22-\mathrm{SAFM}$} & \multicolumn{1}{c}{$33-\mathrm{SAFM}$} & \multicolumn{1}{c}{$33-22$} \\
\hline
Native zero field & -5.598 & -7.549 & -1.952 \\
Equal $|M_d|$ ($2.386\,\mu_B$) & -3.579 & -5.530 & -1.951 \\
Native $|M_d|$, $K_q=4\;\mathrm{eV}$ & -1.835 & -4.372 & -2.537 \\
\end{tabular}
\end{ruledtabular}
\end{table}

\begin{figure*}[tbp]
\centering
\includegraphics[width=\textwidth]{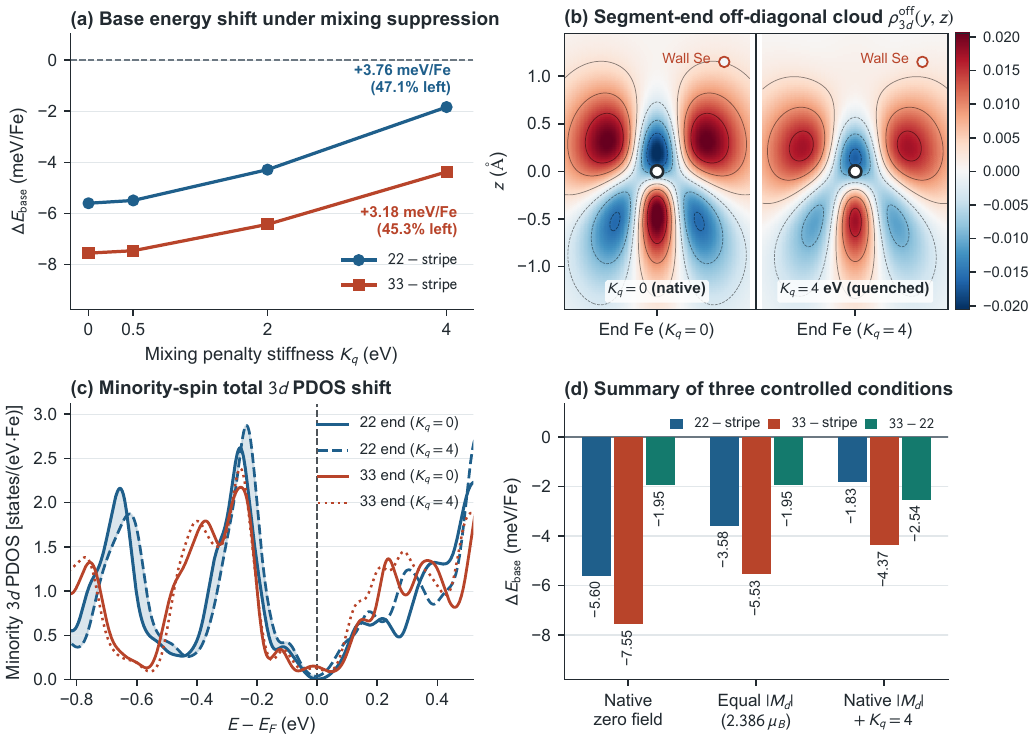}
\caption{Controlled suppression of segment-end off-diagonal mixing at fixed native Fe moments on $R_0$. (a) Base-functional energy differences $\Delta E_{\mathrm{base}}$ relative to SAFM versus penalty stiffness $K_q$, annotated with the energy rise and remaining mixing weight $X(4)/X(0)$ at $K_q=4\;\mathrm{eV}$. (b) Pure off-diagonal minority-spin polarization cloud $\rho_{3d}^{\mathrm{off}}(y,z)$ on a trimer segment-end Fe at $K_q=0$ (left) and $K_q=4\;\mathrm{eV}$ (right); the upper-right circle marks the adjacent domain-wall Se bridge. (c) Total minority-spin Fe $3d$ PDOS on 22 and 33 segment ends before and after quenching ($K_q=0$ vs $4\;\mathrm{eV}$). (d) Direct comparison of the three core controlled conditions listed in Table~\ref{tab:controls}.}
\label{fig:quench}
\end{figure*}

To test whether the tilted off-diagonal segment-end clouds in Fig.~\ref{fig:clouds_pdos}(a,b) actively drive the stabilization of 22 and 33 over SAFM rather than merely accompanying domain-wall symmetry breaking, we hold every Fe atom at its own zero-field native moment ($K_M=2\;\mathrm{eV}$ combined with longitudinal fine-tuning so that $\delta M_{\max}\le 0.0028\,\mu_B$ and $P_M\le 0.0036\;\mathrm{meV/Fe}$) while ramping $K_q=0.5, 2, 4\;\mathrm{eV}$ uniformly across all 24 Fe sites. Because SAFM satisfies $q_1=q_2=0$ by symmetry, its base energy shifts by less than $10^{-5}\;\mathrm{meV/Fe}$ at $K_q=4\;\mathrm{eV}$, providing a stationary reference.

Table~\ref{tab:controls} and Fig.~\ref{fig:quench} present the measured stabilization cost. Defining the mean squared mixing weight per Fe as $X=N_{\mathrm{Fe}}^{-1}\sum_{i,\sigma,p} q_{ip\sigma}^2$, natural 22 and 33 start at $X(0)=8.70\times 10^{-3}$ and $7.17\times 10^{-3}$, respectively. Ramping to $K_q=4\;\mathrm{eV}$ reduces $X$ to $47.1\%$ (22) and $45.3\%$ (33) of its zero-field value, raising $\Delta E_{\mathrm{base}}$ relative to SAFM monotonically [Fig.~\ref{fig:quench}(a)]: 22 rises from $-5.598$ to $-1.835\;\mathrm{meV/Fe}$ ($+3.763\;\mathrm{meV/Fe}$), and 33 rises from $-7.549$ to $-4.372\;\mathrm{meV/Fe}$ ($+3.177\;\mathrm{meV/Fe}$). Per unit of removed squared mixing, $[E_{\mathrm{base}}(K_q)-E_{\mathrm{base}}(0)]/[X(0)-X(K_q)]$ equals $0.817$ (22) and $0.809\;\mathrm{eV}/e^2$ (33) at $K_q=4\;\mathrm{eV}$---virtually identical slopes confirming that segment ends in both phases draw on the same local stabilization mechanism.

Figure~\ref{fig:quench}(b,c) connects this energy penalty directly to real-space and spectral changes. Isolating the off-diagonal minority-spin cloud $\rho_{3d}^{\mathrm{off}}(\mathbf{r})=\sum_{\mu\neq\nu} n^{\min}_{\mu\nu}\phi_\mu(\mathbf{r})\phi_\nu(\mathbf{r})$ on a trimer segment-end Fe [Fig.~\ref{fig:quench}(b)] shows a four-lobe polarization tilted toward the domain-wall Se bridge that visibly contracts at $K_q=4\;\mathrm{eV}$. In parallel, the total minority-spin $3d$ PDOS [Fig.~\ref{fig:quench}(c)] reveals that suppressing $q_1,q_2$ shifts the occupied hybridization peaks near $-0.65$, $-0.40$, and $-0.25\;\mathrm{eV}$ upward toward $E_F$ (shaded area), directly explaining the loss of band-hybridization stabilization.

Crucially, this same control separates short-segment stabilization from segment-length selection [Fig.~\ref{fig:quench}(d) and Table~\ref{tab:controls}]. Because $100\%$ of Fe sites in 22 are segment ends compared with $2/3$ in 33, partially suppressing segment-end mixing penalizes 22 by $0.586\;\mathrm{meV/Fe}$ more than 33 and \emph{widens} $\Delta E_{\mathrm{base}}(33-22)$ from $-1.952$ to $-2.537\;\mathrm{meV/Fe}$. On a per-Fe basis, segment-end $q_1,q_2$ mixing favors dimer 22 over trimer 33; it accounts for the shared stabilization of short segments below stripe order, not for trimer's lead over dimer.

\section{Trimer--Dimer Splitting: Moment Control, Intra-Segment Differentiation, and Directional Fields}\label{sec:splitting}

\begin{figure*}[tbp]
\centering
\includegraphics[width=\textwidth]{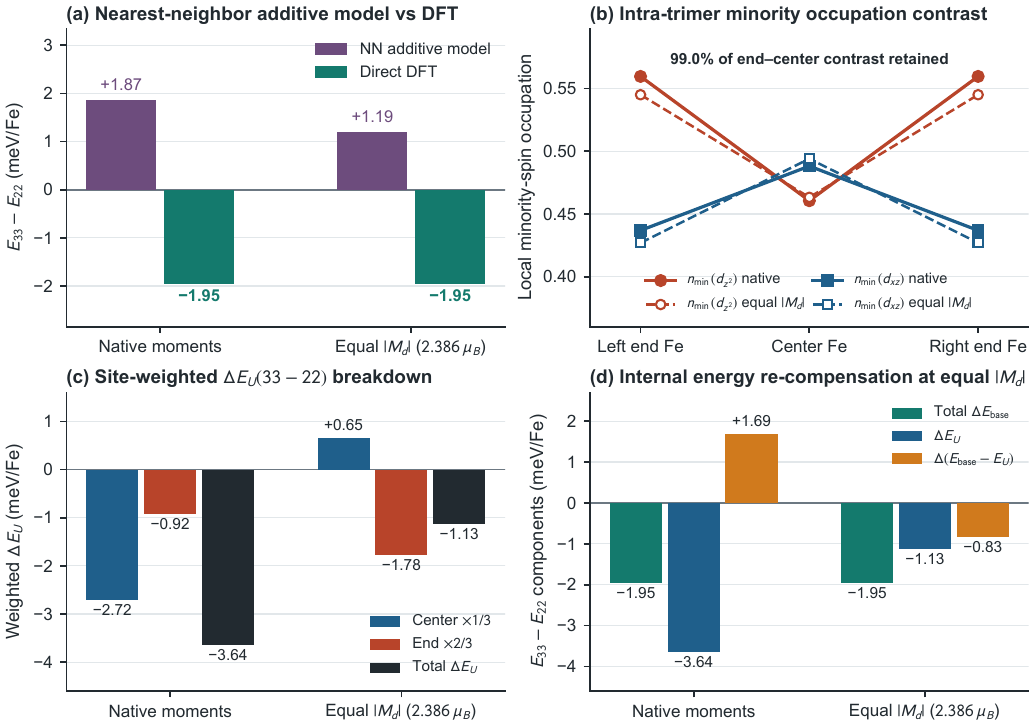}
\caption{Origin of the trimer--dimer fine splitting on $R_0$. (a) Parameter-free nearest-neighbor spin-environment additive prediction, Eq.~\eqref{eq:nn_model}, compared with direct DFT base energies at both native and matched ($2.386\,\mu_B$) Fe moments. (b) Minority-spin $d_{z^2}$ and $d_{xz}$ occupations across the trimer (left end, center, right end) before and after equal-moment matching. (c) Site-weighted central ($1/3$) and segment-end ($2/3$) contributions to $\Delta E_U(33-22)$ relative to 22. (d) Preservation of total $\Delta E_{\mathrm{base}}(33-22)\approx -1.95\;\mathrm{meV/Fe}$ alongside internal re-compensation between $\Delta E_U$ and $\Delta(E_{\mathrm{base}}-E_U)$.}
\label{fig:mechanism}
\end{figure*}

Could the $-1.95\;\mathrm{meV/Fe}$ lead of 33 over 22 simply stem from differences in local magnetic moment amplitude (native $|M_d|$ is $2.3025\,\mu_B$ in 22, versus $2.4100\,\mu_B$ at 33 centers and $2.2834\,\mu_B$ at 33 ends)? Row 2 of Table~\ref{tab:controls} answers this directly. Matching all 24 Fe moments in both 22 and 33 to the uniform SAFM value $2.3859\,\mu_B$ (residual $\le 1.5\times 10^{-4}\,\mu_B$ in 22 and $\le 1.3\times 10^{-3}\,\mu_B$ in 33) costs both multimers nearly identical energies relative to SAFM---$2.019$ and $2.020\;\mathrm{meV/Fe}$, moving them to $-3.579$ and $-5.530\;\mathrm{meV/Fe}$---while leaving $\Delta E_{\mathrm{base}}(33-22)$ virtually unchanged at $-1.951\;\mathrm{meV/Fe}$. Local moment relaxation thus contributes a uniform $\sim 2.02\;\mathrm{meV/Fe}$ to both short-segment phases, without explaining why 33 beats 22.

Equal-moment matching also sharpens a parameter-free test of nearest-neighbor spin-environment additivity. Counting only nearest neighbors along the chain, trimer 33 comprises $2/3$ dimer-like segment ends (one parallel neighbor) and $1/3$ stripe-like central sites (two parallel neighbors). Any additive model based on nearest-neighbor spin environments therefore predicts
\begin{align}
E_{33}^{\mathrm{pred}} &= \frac{2}{3}E_{22} + \frac{1}{3}E_{\mathrm{SAFM}}, \nonumber\\
\Delta E_{33-22}^{\mathrm{pred}} &= -\frac{1}{3}\Delta E_{22-\mathrm{SAFM}}.
\label{eq:nn_model}
\end{align}
Since $\Delta E_{22-\mathrm{SAFM}}<0$, Eq.~\eqref{eq:nn_model} necessarily places 33 \emph{above} 22. As Fig.~\ref{fig:mechanism}(a) shows, it predicts $+1.866\;\mathrm{meV/Fe}$ at native moments (wrong sign, error $3.818\;\mathrm{meV/Fe}$) and still predicts $+1.193\;\mathrm{meV/Fe}$ after all local moment differences are removed (vs $-1.951\;\mathrm{meV/Fe}$ actual, error $3.144\;\mathrm{meV/Fe}$). A trimer cannot be constructed additively from two dimer ends plus one stripe center; electronic coherence across the entire three-site segment matters decisively.

The primary on-site signature of this intra-segment structure is the minority-spin orbital differentiation that survives equal-moment matching [Fig.~\ref{fig:mechanism}(b)]. At native moments, central and segment-end Fe sites in 33 invert their $d_{z^2}$ and $d_{xz}$ occupation order ($n_{z^2}^{\mathrm{C}}=0.4606 < n_{xz}^{\mathrm{C}}=0.4882$, versus $n_{z^2}^{\mathrm{E}}=0.5597 > n_{xz}^{\mathrm{E}}=0.4369$). Even when all Fe moments are locked to $2.3859\,\mu_B$, the two site classes retain distinct orbital configurations:
\begin{align}
n_{z^2}^{\mathrm{C}} &= 0.4633, \qquad n_{z^2}^{\mathrm{E}} = 0.5451, \nonumber\\
n_{xz}^{\mathrm{C}}  &= 0.4941, \qquad n_{xz}^{\mathrm{E}}  = 0.4270.
\label{eq:eqm_occ}
\end{align}
Measuring the orbital polarization $P\equiv n_{z^2}^{\min}-n_{xz}^{\min}$, the end-to-center contrast $|P_{\mathrm{E}}-P_{\mathrm{C}}|$ moves only from $0.1504$ to $0.1489$---retaining $99.0\%$ of its native amplitude. Equal local moment amplitude readily accommodates distinct intra-shell orbital states.

Preservation of the total splitting ($-1.951\;\mathrm{meV/Fe}$) does not mean, however, that internal energy components remain frozen [Fig.~\ref{fig:mechanism}(c,d)]. Matching moments slightly compresses the central Fe moment ($2.410\to 2.385\,\mu_B$) while stretching segment-end and dimer moments ($\sim 2.29\to 2.386\,\mu_B$). Consequently, the $1/3$-weighted central contribution to $\Delta E_U(33-22)$ flips sign from $-2.72$ to $+0.65\;\mathrm{meV/Fe}$, shrinking total $\Delta E_U$ from $-3.64$ to $-1.13\;\mathrm{meV/Fe}$, while the complementary term $\Delta(E_{\mathrm{base}}-E_U)$ shifts oppositely from $+1.69$ to $-0.83\;\mathrm{meV/Fe}$. Writing $n^{i\sigma}=\tfrac{1}{5}N_{i\sigma}I_5+\tilde{n}^{i\sigma}$ ($\operatorname{Tr}\tilde{n}^{i\sigma}=0$) in Eq.~\eqref{eq:occ_eu} gives $E_{U,i}=\tfrac{U_{\mathrm{eff}}}{2}\bigl[N_{d,i}-\tfrac{1}{10}(N_{d,i}^2+m_i^2)-\sum_\sigma\operatorname{Tr}(\tilde{n}^{i\sigma})^2\bigr]$: leveling $m_i$ removes the trace-driven Hubbard difference and shifts $2.51\;\mathrm{meV/Fe}$ between $E_U$ and band/electrostatic energy, while the traceless orbital differentiation $\tilde{n}^{i\sigma}$ persists intact across the trimer.

\begin{figure*}[tbp]
\centering
\includegraphics[width=\textwidth]{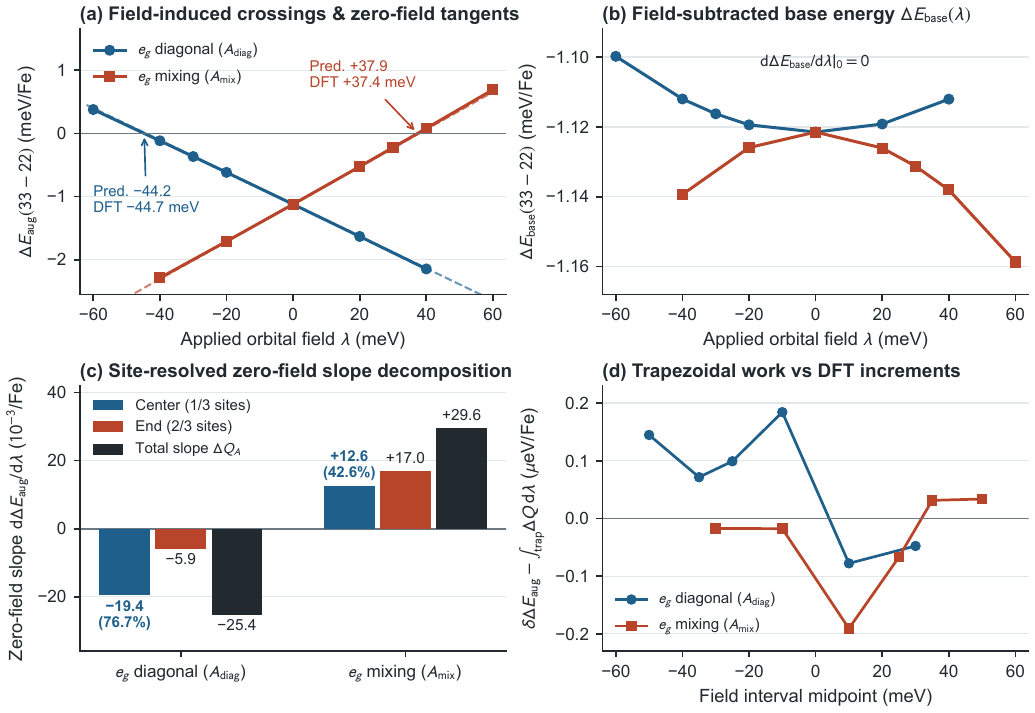}
\caption{Directional $e_g$ linear orbital-field sweeps on frozen native geometries $R_\alpha$ ($\Delta E_{\mathrm{zf}}=-1.121\;\mathrm{meV/Fe}$). (a) Field-augmented energy difference $\Delta E_{\mathrm{aug}}(33-22)$ under $A_{\mathrm{diag}}$ and $A_{\mathrm{mix}}$; dashed lines show pure first-order tangents constructed from zero-field conjugate occupation differences $\Delta Q_A(0)$, predicting crossings within $0.5\;\mathrm{meV}$ of the self-consistent values. (b) Field-subtracted base energy difference $\Delta E_{\mathrm{base}}(\lambda)$, stationary at $\lambda=0$ via Eq.~\eqref{eq:linear_deriv}. (c) Site-resolved zero-field slope decomposition relative to 22, highlighting the central Fe share. (d) Residual between finite-field energy increments and trapezoidal work integrals $\int_{\mathrm{trap}}\Delta Q\,\mathrm{d}\lambda$.}
\label{fig:eg_fields}
\end{figure*}

To probe how this intra-segment orbital contrast couples to directional symmetry-breaking fields, Fig.~\ref{fig:eg_fields} shows self-consistent linear-field sweeps $D=\lambda A$ ($A_{\mathrm{diag}}$ and $A_{\mathrm{mix}}$) on the frozen native geometries $R_\alpha$ ($\Delta E_{\mathrm{zf}}(0)=-1.121\;\mathrm{meV/Fe}$). Defining the conjugate expectation value per Fe as $Q_A(\lambda)=N_{\mathrm{Fe}}^{-1}\sum_{i,\sigma}\operatorname{Tr}[A n^{i\sigma}(\lambda)]$, variational stationarity of $E_{\mathrm{aug}}$ and Eq.~\eqref{eq:ebase} immediately yield
\begin{equation}
\frac{\mathrm{d}E_{\mathrm{aug}}}{\mathrm{d}\lambda} = Q_A(\lambda), \qquad
\frac{\mathrm{d}E_{\mathrm{base}}}{\mathrm{d}\lambda} = -\lambda\,\frac{\mathrm{d}Q_A}{\mathrm{d}\lambda}.
\label{eq:linear_deriv}
\end{equation}
Two quantitative checks follow from Eq.~\eqref{eq:linear_deriv}. First, the zero-field conjugate differences $\Delta Q_{\mathrm{diag}}(0)=-25.36\times 10^{-3}/\mathrm{Fe}$ and $\Delta Q_{\mathrm{mix}}(0)=+29.60\times 10^{-3}/\mathrm{Fe}$ give first-order crossing predictions $h_c^{(1)}=-\Delta E_{\mathrm{zf}}(0)/\Delta Q_A(0)$ of $-44.2$ and $+37.9\;\mathrm{meV}$, matching the self-consistent finite-field crossings at $-44.7$ and $+37.4\;\mathrm{meV}$ to within $0.5\;\mathrm{meV}$ [Fig.~\ref{fig:eg_fields}(a)], with trapezoidal work residuals below $0.2\;\mu\mathrm{eV/Fe}$ across every interval [Fig.~\ref{fig:eg_fields}(d)]. Second, because $\mathrm{d}E_{\mathrm{base}}/\mathrm{d}\lambda=-\lambda\,\mathrm{d}Q_A/\mathrm{d}\lambda$ vanishes identically at $\lambda=0$ along any smooth self-consistent branch, the near-flatness of $\Delta E_{\mathrm{base}}(\lambda)$ in Fig.~\ref{fig:eg_fields}(b) ($\le 0.04\;\mathrm{meV/Fe}$ over $|\lambda|\le 60\;\mathrm{meV}$) quantifies the small second-order intrinsic stiffness of the perturbed electronic density rather than constituting an independent zero-field proof. Decomposing the zero-field phase slopes by site relative to 22 [Fig.~\ref{fig:eg_fields}(c)] reveals pronounced directional selectivity: despite comprising only $1/3$ of the Fe lattice, central Fe supplies $76.7\%$ of the $e_g$ diagonal slope ($-19.4/-25.4\times 10^{-3}/\mathrm{Fe}$), whereas it shares the $e_g$ real-mixing slope more evenly with segment ends ($42.6\%$, $+12.6/+29.6\times 10^{-3}/\mathrm{Fe}$).

\section{Periodic Se-Ligand Modulation and Discussion}\label{sec:ligand_disc}

\begin{figure*}[tbp]
\centering
\includegraphics[width=\textwidth]{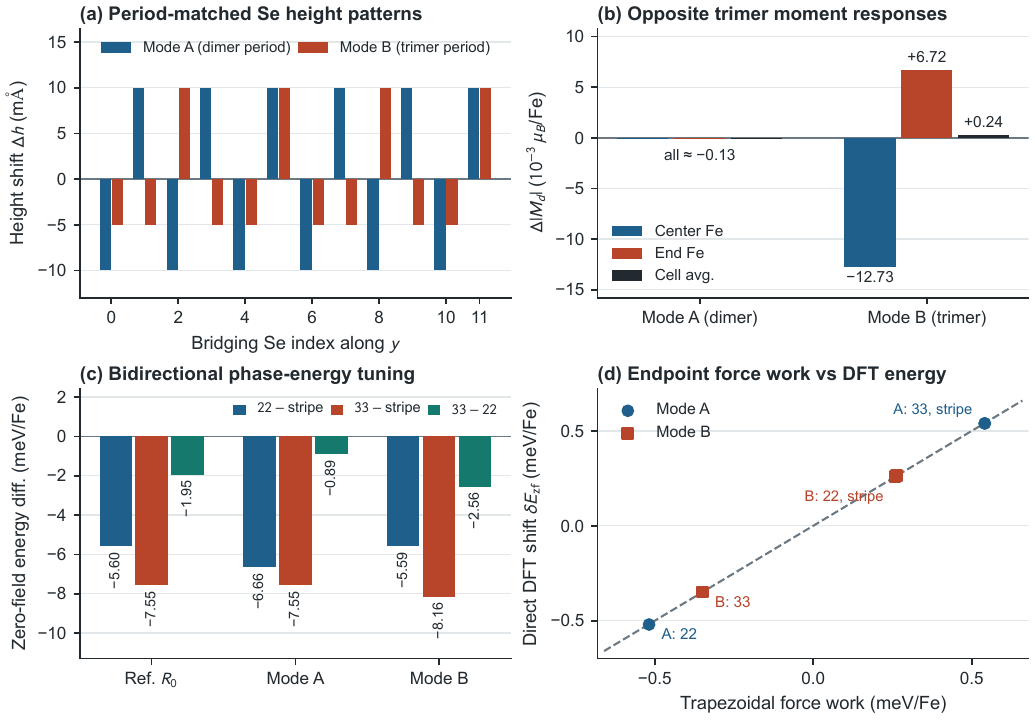}
\caption{Self-consistent electronic and energetic response to period-matched Se height modulations on the fixed square Fe net $R_0$. (a) Zero-mean vertical Se displacement patterns along $y$ matching dimer (Mode A, $\pm 10\;\text{m\AA}$) and trimer (Mode B, $-5,-5,+10\;\text{m\AA}$) periodicities. (b) Local $3d$ moment shifts $\Delta|M_d|$ on central Fe, segment-end Fe, and the cell average inside trimer 33 under Modes A and B. (c) Resulting zero-field phase energy differences relative to reference $R_0$. (d) Endpoint Hellmann--Feynman trapezoidal force work versus direct finite-displacement DFT energy changes $\delta E_{\mathrm{zf}}$ across all six displaced states.}
\label{fig:se_ligand}
\end{figure*}

In real crystals, local vertical displacements of bridging Se ligands relative to the Fe plane act as an intrinsic crystal field directly coupled to the $3d$ orbital texture. To test period-selective spin--ligand coupling while keeping the Fe square net strictly fixed at $R_0$, we apply two zero-mean ($\sum\Delta h=0$) vertical Se modulation patterns [Fig.~\ref{fig:se_ligand}(a)] with all auxiliary orbital fields turned off: Mode~A alternates neighboring Se bridges at the dimer period ($\pm 10\;\text{m\AA}$, rms $10.0\;\text{m\AA}$), whereas Mode~B follows the trimer period $(-5, -5, +10)\;\text{m\AA}$ (rms $7.07\;\text{m\AA}$).

The energetic response is sharply period selective [Fig.~\ref{fig:se_ligand}(c)]. Under dimer-matched Mode~A, 22 lowers its energy by $-0.520\;\mathrm{meV/Fe}$ while mismatched 33 and SAFM rise equally by $+0.540$ and $+0.539\;\mathrm{meV/Fe}$, cutting $\Delta E_{\mathrm{zf}}(33-22)$ more than in half from $-1.952$ to $-0.892\;\mathrm{meV/Fe}$. Under trimer-matched Mode~B, 33 drops by $-0.348\;\mathrm{meV/Fe}$ while mismatched 22 and SAFM rise by $+0.264$ and $+0.258\;\mathrm{meV/Fe}$, widening $\Delta E_{\mathrm{zf}}(33-22)$ to $-2.563\;\mathrm{meV/Fe}$. Inside trimer 33, Mode~B drives strong, nearly cancelling site-resolved electronic responses [Fig.~\ref{fig:se_ligand}(b)]: central Fe loses $\Delta|M_d|=-12.73\times 10^{-3}\,\mu_B$ (with $\Delta N_d=+4.55\times 10^{-3}$, gaining minority $d_{z^2}$ at the expense of $d_{xz}$), whereas the two segment ends gain $\Delta|M_d|=+6.72\times 10^{-3}\,\mu_B$ ($\Delta N_d=-2.08\times 10^{-3}$). Weighted $1:2$, the cell-averaged moment change is only $+0.24\times 10^{-3}\,\mu_B$, explaining why spatially averaged probes easily overlook intra-segment ligand coupling. Across all six displaced states, endpoint Hellmann--Feynman trapezoidal force work $-\tfrac{1}{2}(\mathbf{F}_0+\mathbf{F}_1)\cdot\Delta\mathbf{R}$ reproduces direct DFT energy shifts within $0.0020\;\mathrm{meV/Fe}$ [Fig.~\ref{fig:se_ligand}(d)], confirming smooth linear-elastic coupling at the sub-$0.01\;\text{\AA}$ scale.

Combining the controlled constraints, real-space maps, and ligand responses yields a coherent microscopic picture. In the edge-sharing $\mathrm{FeSe}_4$ layer, every bridging Se mediates L\"owdin $d$--$p$--$d$ kinetic hybridization between adjacent Fe sites~\cite{Lowdin1951}. Across a ferromagnetic bond in SAFM, a given global spin channel connects identical local spin character on both neighbors; across an antiferromagnetic domain wall, that same spin channel connects majority spin on one Fe to minority spin on its neighbor, opening strong virtual intersite hopping while breaking local $y$-reflection symmetry at segment ends. The segment-end Fe $3d$ shell responds by activating $q_1\,(xy\text{--}yz)$ and $q_2\,(xz\text{--}x^2-y^2)$ real mixing to tilt minority-spin lobes toward the domain-wall Se bridge [Figs.~\ref{fig:clouds_pdos}(a,b) and \ref{fig:quench}(b)]. This hybridization lowers both 22 and 33 below SAFM, whereas pushing wall density all the way to N\'eel order ($f_\parallel=0$) crowds minority $d_{z^2}$ states right below $E_F$ [Fig.~\ref{fig:clouds_pdos}(c)] and incurs a large energetic penalty.

Our operator construction also clarifies how these staggered magnetic mixings relate to prior studies of orbital order and moment-dependent magnetism in FeSe. Long \textit{et al.}\ formulated a uniform two-component $E_u$ off-diagonal orbital order parameter in paramagnetic nematic FeSe built from the signed combination $q_1 - q_2$~\cite{Long2020}. Inside staggered magnetic segments, the two ends of each segment face oppositely oriented domain walls so that $q_1$ and $q_2$ alternate sign spatially across the supercell. By penalizing site- and spin-resolved $q_{i1\sigma}^2 + q_{i2\sigma}^2$ jointly at fixed local moments~\cite{Ghosh2024}, our constraint isolates their spatial localization at segment ends and directly quantifies their joint stabilization energy without assigning separate shares to $q_1$ and $q_2$ individually.

Finally, the decoupling uncovered here offers a concrete microscopic insight into ambient-pressure magnetic disorder in bulk FeSe~\cite{Liu2016,Wang2016,Liu2025,LiuROSS2026}. The electronic degrees of freedom that stabilize finite magnetic segments below uniform stripe order (segment-end off-diagonal hybridization plus local moment relaxation, spanning $5$--$8\;\mathrm{meV/Fe}$) do not coincide with those that select dimer versus trimer periodicity (intra-segment $d_{z^2}/d_{xz}$ differentiation and sub-$0.01\;\text{\AA}$ Se height coupling acting on a $1$--$2\;\mathrm{meV/Fe}$ scale). Consequently, local stripe-like short-segment correlations can remain energetically robust even while segment-length periodicity is easily disrupted by thermal, zero-point, or local ligand fluctuations. While static zero-temperature energies establish this hierarchy of microscopic scales, capturing dynamical spin spectra and disorder formation at finite temperature remains a natural task for effective spin--orbital--lattice models built on these parameters.

\section{Conclusions}\label{sec:conclusions}

Using site- and orbital-resolved PAW constraints at fixed common square geometry and controlled local Fe moments, we separated the shared stabilization of staggered short magnetic segments from segment-length selection in bulk FeSe. Partially suppressing segment-end $d_{xy}$--$d_{yz}$ and $d_{xz}$--$d_{x^2-y^2}$ real mixings while holding native Fe moments fixed raises dimer 22 and trimer 33 relative to stripe order by $3.76$ and $3.18\;\mathrm{meV/Fe}$, visibly weakens the four-lobe off-diagonal polarization cloud directed toward domain-wall Se bridges, and shifts occupied minority-spin $3d$ PDOS peaks toward $E_F$, directly establishing these mixings as a primary driver of short-segment stabilization. By contrast, trimer 33's global minimum across $n=2$--$6$ and its $-1.95\;\mathrm{meV/Fe}$ advantage over 22 survive equal-moment matching intact (despite a $2.51\;\mathrm{meV/Fe}$ internal re-compensation between $\Delta E_U$ and remainder energies) and actually widen to $-2.54\;\mathrm{meV/Fe}$ when segment-end mixing is suppressed. Together with the sign failure of nearest-neighbor spin-environment additivity at both native and matched moments, the $99.0\%$ persistence of central-vs-end minority-spin $d_{z^2}/d_{xz}$ contrast, the $76.7\%$ central Fe share of the $e_g$ diagonal field slope, and the bidirectional steering of $E_{33}-E_{22}$ by sub-$0.01\;\text{\AA}$ periodic Se modulations, our results reveal distinct orbital and ligand roles governing short-segment formation versus segment-length selection.

\appendix
\section{Variational Derivative Verification, Structural Batches, and Projection Window Sensitivity}\label{app:details}

To verify exact variational consistency of Eqs.~\eqref{eq:penalties} and \eqref{eq:ebase} inside the \textsc{vasp} self-consistent cycle, we performed centered finite-difference tests ($\delta K=\pm 0.02\;\mathrm{eV}$) around $(K_M,K_q)=(0.70,0.60)\;\mathrm{eV}$ on a four-atom FeSe test cell (Fermi--Dirac smearing $0.12\;\mathrm{eV}$). Numerical derivatives $\partial E_{\mathrm{aug}}^{\mathrm{cell}}/\partial K_q$ and $\partial E_{\mathrm{aug}}^{\mathrm{cell}}/\partial K_M$ match the midpoint occupation expressions $\tfrac{1}{2}\sum q^2$ and $\tfrac{1}{2}\sum(m-t)^2$ with relative errors of $-0.032\%$ and $+0.250\%$, respectively; setting $K_M=K_q=0$ reproduces unmodified \textsc{vasp} free energies to $10^{-8}\;\mathrm{eV}$. Along a fixed-target $K_q$ path on the $2\times 12$ supercell, $\mathrm{d}E_{\mathrm{base}}=-\tfrac{1}{2}K_q\,\mathrm{d}X - N_{\mathrm{Fe}}^{-1}\sum_i[b_i+K_{M,i}(m_i-t_i)]\mathrm{d}m_i$; because $|\delta M_i|\le 0.0028\,\mu_B$, residual moment work is negligible.

\begin{table}[tbp]
\caption{Summary of $E_{33}-E_{22}$ across structural benchmarks and control conditions (in meV/Fe).}
\label{tab:batches}
\begin{ruledtabular}
\begin{tabular}{lld}
Benchmark & Geometry and definition & \multicolumn{1}{c}{$\Delta E_{33-22}$} \\
\hline
Ortho. $O$ & Shared coords, $E_{\mathrm{zf}}$ & -1.845 \\
Square $R_0$ & Shared coords, $E_{\mathrm{zf}}$ & -1.952 \\
Equal-$|M_d|$ $R_0$ & $|M_d|=2.386\,\mu_B$, $E_{\mathrm{base}}$ & -1.951 \\
Native $R_\alpha$ & Relaxed cells (Fig.~\ref{fig:eg_fields}), $E_{\mathrm{zf}}$ & -1.121 \\
\end{tabular}
\end{ruledtabular}
\end{table}

Table~\ref{tab:batches} compares $\Delta E(33-22)$ across all structural benchmarks used in this work. Along the stepwise relaxation path connecting a common reference to the independently relaxed native geometries $R_\alpha$ used for Fig.~\ref{fig:eg_fields}, introducing mean Se height, in-plane Fe relaxation, and remaining Se displacements moves $\Delta E_{\mathrm{zf}}(33-22)$ sequentially through $-2.517$, $-2.441$, $-1.019$, and $-1.121\;\mathrm{meV/Fe}$; in-plane Fe dimerization allows 22 to recover $1.42\;\mathrm{meV/Fe}$ relative to 33 (verified within $0.0055\;\mathrm{meV/Fe}$ by endpoint force work). Using fixed shared coordinates $R_0$ in Secs.~\ref{sec:zero_field}--\ref{sec:splitting} isolates the purely electronic competition from this elastic Fe relaxation.

Finally, we note the energy-window sensitivity of cross-site wavefunction projection coherences $\sum_{n\mathbf{k}\in W} c_{ia,n\mathbf{k}}^* c_{jb,n\mathbf{k}}$. While useful for identifying candidate metal--ligand channels, this quantity cannot be equated with a bonding stabilization energy: for the $d_{z^2}$--$p_z$ channel on a trimer segment-end Fe on $R_0$, the ratio of projection coherence across the domain-wall Se bridge to that across the interior parallel-spin Se bridge changes from $7.71$ ($[-0.3,0]\;\mathrm{eV}$) to $0.44$ ($[-0.1,0]\;\mathrm{eV}$) and $0.14$ (all occupied states), reflecting phase cancellations between bonding and antibonding manifolds. Section~\ref{sec:ligand_disc} and Fig.~\ref{fig:se_ligand} therefore rely exclusively on self-consistent Se displacement energetics and Hellmann--Feynman force work to quantify ligand coupling.

\bibliographystyle{apsrev4-2}
\bibliography{references}

\end{document}